\documentclass[12pt,nobysame]{amsart}
\usepackage{amsfonts,amsmath,amssymb,amscd,amsthm,enumerate,mathtools}
\usepackage{comment}
\usepackage[backend=biber,style=numeric,sorting=nyt]{biblatex}
\providecommand{\noopsort}[1]{}
\usepackage{geometry}
\usepackage{xcolor}
\usepackage{adjustbox}
\usepackage[all]{xy}
\usepackage{stmaryrd}
\usepackage{hyperref}
\usepackage{cleveref}
\usepackage{braket}

\newtheorem{theorem}{Theorem}
\newtheorem{prop}[theorem]{Proposition}
\newtheorem{lem}[theorem]{Lemma}
\newtheorem{cor}[theorem]{Corollary}
\theoremstyle{definition}

\newtheorem{rem}[theorem]{Remark}
\newtheorem{mydef}[theorem]{Definition}
\newtheorem{example}[theorem]{Example}

\renewcommand{\epsilon}{\varepsilon}

\def\C{\mathbb{C}}

\def\Z{\mathbb{Z}}

\def\N{\mathbb{N}}

\def\Q{\mathbb{Q}}

\def\<{\langle}
\def\>{\rangle}
\def\Span{{\rm span}}

\def\tNLA{$2$-NLA}
\def\tNLAs{$2$-NLAs}
\newcommand{\BigWedge}{\mathord{\adjustbox{valign=B,totalheight=.6\baselineskip}{$\bigwedge$}}}
\newcommand{\BCH}{\mathsf{BCH}}
\newcommand{\GapBCH}{\mathsf{GapBCH}}
\newcommand{\frakg}{\mathfrak{g}}
\newcommand\K{{\mathbb{K}}}
\newcommand{\PSPACE}{\mathsf{PSPACE}}
\newcommand{\QMA}{\mathsf{QMA}}
\newcommand{\QMAo}{\mathsf{QMA}_1}
\newcommand{\PreciseQMA}{\mathsf{PreciseQMA}}
\newcommand\Hil{\mathfrak{H}}
\newcommand\poly{\mathrm{poly}}

\usepackage{multicol} 

\begin{document}
\title{Lie Algebra Cohomology and the Quantum Satisfiability Problem}
\author{Marco Aldi}
\address{Department of Mathematics and Applied Mathematics, Virginia Commonwealth University, Richmond, VA, USA}
\email{maldi2@vcu.edu}
\author{Sevag Gharibian}
\address{Department of Computer Science and Institute for Photonic Quantum Systems (PhoQS), Paderborn University, Paderborn, Germany}
\email{sevag.gharibian@upb.de}
\author{Dorian Rudolph}
\address{Department of Computer Science and Institute for Photonic Quantum Systems (PhoQS), Paderborn University, Paderborn, Germany}
\email{dorian.rudolph@upb.de}
\begin{abstract}
Motivated by topological data analysis, a recent line of work has revealed that computing (co)homology is closely tied to the Quantum Satisfiability problem (QSAT): (co)homology classes are zero-energy states of supersymmetric Hamiltonians, and deciding whether clique homology is non-trivial is $\QMAo$-hard. These connections, however, rely on intricate gadget constructions. We give a canonical, gadget-free dictionary between QSAT and cohomology via the Dani--Mainkar construction, which views (2-step nilpotent) Lie algebras as graphs whose edges may be superposed. For every strictly 2-local QSAT instance on $n$ qudits, we construct a \tNLA whose $n$-th basic cohomology is canonically isomorphic to the space of satisfying states; clauses become brackets whose structure constants are the clause amplitudes, generalizing the reduction of SAT to Independent Set. Using this dictionary, we prove that deciding non-vanishing of basic cohomology is $\PSPACE$-complete and, under an inverse-polynomial spectral promise, $\QMA$-complete, whereas for graphs it is the $\mathsf{NP}$-complete Independent Set problem. As a topological consequence, deciding non-vanishing of the basic cohomology of a compact 2-step nilmanifold in a given degree is $\PSPACE$-complete. Finally, higher brackets of 2-step nilpotent $L_\infty$-algebras extend the dictionary to clauses of arbitrary locality.
\end{abstract}
\providecommand{\keywords}[1]
{
  \small	
  \textbf{\textit{Keywords---}} #1
}

\maketitle

\section{Introduction}\label{sec:intro3}

NP-complete problems are ubiquitous throughout the sciences, from computer science to mathematics to biology. In contrast, the vast majority of problems complete for Quantum Merlin-Arthur ($\QMA$), the canonical quantum generalization of NP, stem from quantum mechanics itself: Estimating ground state energies of local Hamiltonians~\cite{kitaevClassicalQuantumComputation2002,Bravyi06}, checking consistency of local density operators~\cite{liuConsistencyLocalDensity2006}, testing non-identity for quantum circuits~\cite{janzingNONIDENTITYCHECKQMACOMPLETE2005}, and so forth (see~\cite{bookatzQMAcompleteProblems2014} for a survey). Indeed, almost all known complete problems for $\QMA$ (or its perfect-completeness variant, $\QMAo$, now known to equal $\QMA$~\cites{GR,LV26}), involve quantum circuits or channels, Hamiltonians, quantum states, etc. There is, however, at least one known deviant source of ``non-quantum'' QMA-hard yet natural problems: \emph{homology}. 

Specifically, the following fundamental topological problem turns out to be $\QMAo$-hard: \emph{Given a simplicial complex of dimension $n$, does it have a $k$-dimensional hole?} This result was the culmination of a line of works~\cite{lloydQuantumAlgorithmsTopological2016,CadeCrichigno24,CrichignoKoehler24,KingKoehler26,rudolphUniversalGatesetQMA12026} involving complicated QMA-hardness gadget constructions. The purpose of this work is to give a much simpler, natural ``dictionary'' between homology and QMA, by going via the Dani--Mainkar construction \cite{DaniMainkar05} mapping graphs to ($2$-step nilpotent) Lie algebras. Thus, the complexes we obtain QMA-hardness for will not be motivated by Topological Data Analysis (TDA) (as the previous works were), but in exchange we make it much easier to derive rigorous hardness reductions linking graph theory, homology groups, and ground spaces of Hamiltonians. This, we hope, will provide a fruitful avenue for discovering new QMA-hard problems. 

\medskip\noindent\textbf{Why homology?} 
For completeness, we begin by reviewing the link between topology and quantum complexity: \emph{supersymmetry} \cites{Witten82,Hori03}. Identify each oriented $k$-simplex $\{v_0,\ldots,v_k\}$ with the fermionic state $c^\dagger_{v_0}\cdots c^\dagger_{v_k}\ket{0}$, in which the vertices $v_0,\ldots,v_k$ are occupied by fermions; the antisymmetry of fermions accounts for the orientation signs of simplicial homology. The coboundary map $\partial^\dagger$ adds a fermion (subject to the constraint that the occupied vertices still form a simplex), the boundary map $\partial$ removes one, and $\partial^2=0$. Such a system consists of a Hilbert space graded by fermion number and a \emph{supercharge} $Q$, here $Q=\partial^\dagger$, which changes the fermion number by one and satisfies $Q^2=0$. Its Hamiltonian $H=QQ^\dagger+Q^\dagger Q$, here the \emph{combinatorial Laplacian}, is positive semidefinite, and $H\ket\psi=0$ holds if and only if $Q\ket\psi=0$ and $Q^\dagger\ket\psi=0$. Leveraging Hodge theory, one obtains that the zero-energy states with $k+1$ fermions are thus in bijection with the $k$-th (co)homology classes. Conversely, deciding whether a (co)homology group is non-zero amounts to deciding whether a sparse Hamiltonian has a zero-energy state. This yields the bridge to the Quantum Satisfiability problem (QSAT) \cite{Bravyi06}, the canonical $\QMAo$-complete problem, which roughly asks: \emph{Given a positive semidefinite Hamiltonian $H$, does it have a zero eigenvector?}

\medskip\noindent\textbf{Previous work.} Leveraging this link, Cade and Crichigno \cite{CadeCrichigno24} introduced the $k$-local cohomology problem, showed it is $\QMAo$-hard and, in some cases, contained in $\QMA$; their problem is already a gapped one, with an inverse-polynomial promise on the Laplacian. Crichigno and Kohler \cite{CrichignoKoehler24} improved this by showing that deciding whether a simplicial complex has non-trivial homology is $\QMAo$-hard, \emph{even for clique complexes\footnote{The clique complex of a graph $G$ has the $(k+1)$-cliques of $G$ as its $k$-simplices; it is specified succinctly by $G$, although it may have exponentially many simplices. In the fermionic picture, the clique condition is a 2-local hard-core constraint forbidding fermions on non-adjacent vertices, and this is what makes local Hamiltonians appear.}}, answering a long-standing question of Kaibel and Pfetsch \cite{KaibelPfetsch03}. Unlike~\cite{CadeCrichigno24} however, their result does not yield a promise on the spectral gap of the Laplacian, precluding containment in $\QMA$. King and Kohler \cite{KingKoehler26} added such a promise for clique complexes: if the combinatorial Laplacian is either singular or has an inverse-polynomial spectral gap, clique homology on vertex-weighted graphs is $\QMAo$-hard and contained in $\QMA$. Rudolph \cite{rudolphUniversalGatesetQMA12026} then pinned down the complexity on both sides of the gap question: with the promise, the problem is $\QMAo$-complete for a suitable gateset, and without it the problem is $\PSPACE$-complete. Hayakawa \cite{Hayakawa26} showed the vertex weights can be removed, and Rayudu \cite{Rayudu24} proved, for the independence complex of a vertex-weighted graph, that estimating the minimum eigenvalue of the Laplacian is $\QMA$-hard.

\medskip\noindent\textbf{This work: A new connection between cohomology and $\QMAo$.} The works above established a deep connection between homology and $\QMAo$. Their proofs, however, are involved. In this work, we give a simpler, more expressive connection between cohomology and $\QMAo$ via the \emph{Dani--Mainkar (DM) construction} \cite{DaniMainkar05}, which we begin by outlining. Given a finite simple graph $G$, DM assigns the 2-step nilpotent Lie algebra (\tNLA) $\mathcal L(G)$ (see \Cref{sec:lie} for definitions) spanned by a vector $x_i$ for each vertex and a vector $x_{i,j}$ for each edge, with brackets $[x_i,x_j]=x_{i,j}$ on edges and all other brackets zero. By a theorem of Mainkar \cite{Mainkar15}, two graphs are isomorphic if and only if their Lie algebras are, so information about $G$ is preserved in passing from $G$ to $\mathcal L(G)$. Specifically, the dimension of $\mathcal L(G)$ is the number of vertices plus the number of edges, and its first Betti number is the number of vertices. Less obviously \cite{AGGHK2}, the number of independent sets of size $k$ in $G$ equals the dimension of the $k$-th \emph{basic cohomology} group $H^k_B(\mathcal L(G))$. At this point, we pause to clarify that our goal is to study the complexity of computing the basic cohomology of \emph{arbitrary} $2$-NLA's, including (but not restricted to) those arising from DM.

Having gone from graphs to $2$-NLA's, we next consider the \emph{Chevalley--Eilenberg} complex of any $2$-NLA, which carries similar supersymmetric behavior as outlined earlier. It is the Fock space of two species of fermions, one attached to the generators (the ``vertices'') and one to the brackets (the ``edges''). The Chevalley--Eilenberg differential is a supercharge, and basic cohomology classes are the zero-energy states in which only vertex fermions are excited. The key observation we make is: 
\begin{quote}
\emph{The Hilbert space of $n$ qudits of dimensions $d_1,\ldots,d_n$ is canonically isomorphic to the $n$-th basic cohomology group $H^n_B(\mathcal L(K_{d_1}+\cdots+K_{d_n}))$. }
\end{quote}
Here, $K_d$ denotes the complete graph on $d$ vertices, $K_{d_1}+\cdots+K_{d_n}$ is the disjoint union of $n$ such cliques, one per qudit, and $\mathcal L(\cdot)$ is the Dani--Mainkar Lie algebra of a graph. 

In slightly more detail, choosing an independent set of size $n$ amounts to choosing one vertex from each clique, that is, a computational basis state. Write $y^l_0,\ldots,y^l_{d_l-1}$ for the vertex generators of the $l$-th clique. A 2-local clause $\ket{\psi}\bra{\psi}$ acting on qudits $p'$ and $p''$ is then encoded by adjoining a single central element $z_p$ with
\begin{equation}
[y_i^{p'},y_j^{p''}]=\psi_{i,j}\,z_p .
\end{equation}
This is a \emph{superposition of edges}. When $\ket\psi=\ket{a,b}$ is a computational basis state, it is literally the edge joining vertex $a$ of the $p'$-th clique to vertex $b$ of the $p''$-th clique. That edge forbids the pair $(a,b)$, exactly as in the textbook classical reduction of 2-CSP to Independent Set. Thus, restricting the basic Laplacian to the sector with one vertex fermion per clique yields precisely a $2$-local Hamiltonian, \emph{term by term}, i.e. like a dictionary. Moreover, the mapping has a number of advantages:
\begin{enumerate}
\item \emph{It is canonical and gadget-free.} The structure constants of the Lie algebra are the amplitudes of the clauses, with no weights to tune and no perturbative analysis. Note our hardness results do inherit the circuit-to-Hamiltonian constructions behind the $\QMAo$-hardness of 2-QSAT on qudits \cites{eldarQuantumSATQutritCinquit2008,RGN}; the point is that no further gadgets are needed to pass from QSAT to cohomology. 
This contrasts with previous reductions to clique homology \cites{CrichignoKoehler24,KingKoehler26,rudolphUniversalGatesetQMA12026,Hayakawa26}, which rely on gadget complexes. The exception is the reduction of~\cite{CadeCrichigno24}, which is also gadget-free. However, there, the complex is specified by a local supercharge on a fermionic Fock space rather than by a natural combinatorial object like a graph; the Dani--Mainkar construction thus offers both directness and ``naturalness''.

\item \emph{It is exact and compact.} Satisfying states correspond isomorphically to basic cohomology classes, and the Lie algebra has dimension linear in the size of the instance: one generator per qudit basis state and one central element per clause, with no gadget overhead.

\item \emph{It extends to arbitrary locality.} Replacing graphs by hypergraphs and Lie algebras by 2-step nilpotent $L_\infty$-algebras \cite{AldiBevins24} encodes $k$-local clauses by $k$-ary brackets. In other words, the dictionary itself is locality-preserving. We remark that higher locality is \emph{not} needed for hardness here, since 2-QSAT on qu\emph{d}its is already $\QMAo$-hard~\cite{eldarQuantumSATQutritCinquit2008,RGN}. 
\end{enumerate}
Conceptually, the construction realizes the principle that \tNLAs\ are \emph{generalized graphs in which edges may be superposed}.

\medskip\noindent\textbf{Results.}
We now state our main results informally. All complexity results are derived from the dictionary in (a) below, which is essentially what was sketched in the introduction above.

\begin{enumerate}[(a)]
\item \emph{The dictionary} (Theorem~\ref{thm:two-qsat-basic-cohomology}). For every strictly 2-local QSAT instance $I$ on $n$ qudits we construct a \tNLA\ $\mathfrak g_I$ with a clique partition such that $H^n_B(\mathfrak g_I)$ is canonically isomorphic to the space of satisfying states of $I$. In particular, $I$ is satisfiable if and only if the independence number of $\mathfrak g_I$ equals $n$. Note the theorem is phrased for rank-one clauses; higher-rank projectors are split into rank-one pieces, as in the proof of Theorem~\ref{thm:PSPACE}.

\vspace{2mm}
\item \emph{Warmup: $\QMA$-completeness of the gapped independence number} (Theorem~\ref{thm:gapped-hardness} and Corollary~\ref{cor:QMA}). This lays down the basic groundwork for showing hardness results in this paper. Specifically, \Cref{thm:gapped-hardness} shows it is $\QMAo$-hard to decide whether $H^n_B(\mathfrak g)\neq 0$ or the basic Laplacian has an inverse-polynomial spectral gap in degree $n$. This result follows from the dictionary above, and the approach is reused again repeatedly. 

Note \Cref{thm:gapped-hardness} does not give a matching upper bound --- this is because at this warmup stage, the problem is not sufficiently restricted. To hack together a simple proof of containment in $\QMAo$ at this stage (Corollary~\ref{cor:QMA}), we add the unnatural assumptions that a clique partition and an adapted orthonormal basis are part of the input. Then, when the associated Hamiltonian has polynomially bounded norm, we can show $\QMA$-completeness, and subsequently apply $\QMA=\QMAo$ \cites{GR,LV26},\footnote{Since perfect completeness can be destroyed by approximate gate synthesis, the class $\QMAo$ is in general only defined relative to a choice of gateset \cite{rudolphUniversalGatesetQMA12026}. Accordingly, the equality $\QMA=\QMAo$ is to be read with respect to a fixed gateset; in \cite{LV26} it is proved for the gateset $\{H,X,\mathrm{Toffoli},S\}$, whose entries lie in $\Q(i)$, as required by our reductions.}. 

The next pair of results, (c) and (d), however, fully formalize the basic cohomology problem for \tNLAs\ (Definition \ref{def:bch}) and its gapped variant (Definition \ref{def:gappedBCH}), and prove corresponding completeness results without these assumptions.

\vspace{2mm}
\item \emph{$\PSPACE$-completeness of basic cohomology} (Theorem~\ref{thm:PSPACE}). Without a promise gap, deciding whether $H^n_B(\mathfrak g)\neq 0$ for a \tNLA\ with structure constants in $\Q(i)$ (i.e. the basic cohomology problem for \tNLAs\ (Definition \ref{def:bch})) is $\PSPACE$-complete, and by a realification argument the same holds over $\Q$. For Dani--Mainkar algebras the same question is the $\mathsf{NP}$-complete Independent Set problem, so this measures the added complexity of passing from graphs to general \tNLAs. Via the theorems of Malcev \cite{CorwinGreenleaf90} and Nomizu \cite{Nomizu54}, it follows that deciding non-vanishing of the basic cohomology of a compact 2-step nilmanifold is $\PSPACE$-complete. Hardness rests on exponentially small gaps (i.e. through $\PreciseQMA_1$, which is $\QMAo$ with exponentially small promise gap~\cite{feffermanCompleteCharacterizationUnitary2018}), and the topological statement concerns basic cohomology, not the full de Rham Betti numbers.

\vspace{2mm}
\item \emph{$\QMA$-completeness without a clique partition} (Theorem~\ref{thm:GapBCH}). Next, we study the \emph{gapped} basic cohomology problem (Definition \ref{def:gappedBCH}) for arbitrary \tNLAs\ with structure constants $\gamma^k_{i,j}\in \Q(i)$, normalized so that $|\gamma^k_{i,j}|\le 1$, where we obtain $\QMA$-completeness. Unlike above, we no longer assume that a clique partition is given as part of the input.

\vspace{2mm}
\item \emph{Arbitrary locality} (Theorem~\ref{thm:Linfty-qsat}). Every QSAT instance, of any locality, corresponds in the same canonical way to a 2-step nilpotent $L_\infty$-algebra whose degree-$n$ basic cohomology is the satisfying subspace. At present this is a structural correspondence; we do not separately develop the complexity theory of $L_\infty$-algebras.
\end{enumerate}

\medskip\noindent\textbf{Further comparison to previous work, including tensor isomorphism.}
Our results belong to the program relating (co)homology and quantum constraint satisfaction \cites{CadeCrichigno24,CrichignoKoehler24,KingKoehler26,rudolphUniversalGatesetQMA12026,Hayakawa26,Rayudu24}, whose common theme is the complexity of supersymmetric fermionic systems. The main difference is the cohomology theory involved. Previous works encode quantum constraints into the simplicial homology of clique or independence complexes, which requires gadgets. We instead use Lie algebra cohomology, in which superpositions of edges are built in, and this is what makes a canonical dictionary possible. Our complexity landscape mirrors the one now established for clique homology: $\QMAo$-hardness with a spectral promise \cites{KingKoehler26,rudolphUniversalGatesetQMA12026,Hayakawa26} and $\PSPACE$-completeness without one \cite{rudolphUniversalGatesetQMA12026}. Our reductions over $\Q(i)$ and $\Q$ likewise rely on an exactly representable gateset, in the spirit of \cite{rudolphUniversalGatesetQMA12026}. Rayudu \cite{Rayudu24} studies a fermionic generalization of Independent Set, a hopping Hamiltonian on a Hilbert space naturally identified with our $H^k_B(\mathcal L(G))$. The perspective of \tNLAs\ as generalized graphs was also used in \cites{AGGHK2,AGGHK}.

\medskip\noindent\emph{Relation to tensor isomorphism.} The Dani--Mainkar construction has appeared independently in the work of Grochow and Qiao \cite{GrochowQiao19} on isomorphism problems for tensors, groups and cubic forms. They use it only implicitly, as a map from graphs to spaces of alternating matrices (equivalently, 2-step nilpotent Lie algebras), without connecting it to the Dani--Mainkar and Mainkar literature. Their main goals are to show that a broad family of isomorphism problems is Tensor Isomorphism-complete and to obtain a search-to-decision reduction; the construction enters as a direct reduction from Graph Isomorphism to isometry of alternating matrix spaces. They show that isomorphic graphs give isometric spaces, but note that the converse is unclear, and therefore add a gadget forcing the reduction to work. That converse is precisely Mainkar's theorem \cite{Mainkar15}, which holds in characteristic different from 2. In more detail, \cite{GrochowQiao19} and our work are complementary as follows:
\begin{itemize}
\item \emph{Isomorphism versus invariant.} \cite{GrochowQiao19} studies the isomorphism problem: when are two such algebras the same? They show completeness for the class TI of Tensor Isomorphism, which over finite fields lies in $\mathsf{NP}\cap\mathsf{coAM}$ and is therefore unlikely to be $\mathsf{NP}$-hard. We study the computation of an invariant, basic cohomology, and show  $\PSPACE$-completeness in general (Theorem~\ref{thm:PSPACE}) and $\QMA$-completeness under a spectral promise (Theorems~\ref{thm:gapped-hardness} and~\ref{thm:GapBCH}).
\item \emph{Underlying graph problems.} At the level of Dani--Mainkar algebras, their problem specializes to Graph Isomorphism \cites{GrochowQiao19,Mainkar15} and ours to Independent Set \cite{AGGHK2}.
\item \emph{Fields.} All but one of their reductions work over arbitrary fields, while the connection to group theory via Baer's correspondence \cites{Baer38,GrochowQiao19} and the $\mathsf{NP}\cap\mathsf{coAM}$ upper bound concern finite fields. Ours concern $\C$, $\Q(i)$ and $\Q$, where the theorems of Malcev \cite{CorwinGreenleaf90} and Nomizu \cite{Nomizu54} connect to the topology of nilmanifolds.
\end{itemize}

\medskip\noindent\textbf{Open questions.}
Our results leave several natural questions open.
\begin{enumerate}[(i)]
\item \emph{Full cohomology.} We determine the complexity of \emph{basic} cohomology. What is the complexity of computing the full Betti numbers of a \tNLA, or equivalently, for rational structure constants, the de Rham Betti numbers of a compact 2-step nilmanifold? Even for Dani--Mainkar algebras these numbers are only known in special cases \cites{Kostant61,Sigg96,ArmstrongCairnsJessup97,ABGGLP,ABCDFM}.
\item \emph{Easy cases.} Quantum 2-SAT on qubits is solvable in polynomial time \cite{Bravyi06}, and even in linear time \cites{aradLinearTimeAlgorithm2016,beaudrapLinearTimeAlgorithm2016}. Since a Lie algebra with a given $(2,\ldots,2)$ clique partition defines, by restricting its basic Laplacian, a qubit 2-QSAT instance whose zero-energy space is its degree-$n$ basic cohomology, non-vanishing of the latter can be decided efficiently in this case. What is the Lie-theoretic meaning of these algorithms, and can a $(2,\ldots,2)$ clique partition be found efficiently when it is not part of the input? More generally, which structural restrictions on $\mathfrak g$ make basic cohomology tractable?
\item \emph{Spectral gaps.} The dimension of the kernel of the basic Laplacian, namely that of the basic cohomology, is independent of the chosen inner product, but the spectral gap is not. Is there a natural, basis-independent formulation of the gapped problem, for instance in terms of a canonical metric on $\mathfrak g$, for which $\QMA$-completeness still holds?
\item \emph{Higher arity and other fields.} We establish a dictionary for $L_\infty$-algebras \cite{Stasheff} (Theorem~\ref{thm:Linfty-qsat}), building on the hypergraph extension of the Dani--Mainkar construction \cite{AldiBevins24}. Through this, hardness results are inherited, since $L_\infty$-algebras with only binary brackets are \tNLAs; what remains open is containment, and the dependence on the arity of the brackets. Over finite fields, where Baer's correspondence \cite{Baer38} and the group-theoretic questions studied by Grochow and Qiao \cite{GrochowQiao19} live, the spectral picture is unavailable. What is the complexity of basic cohomology there? Relatedly, does the gadget-free reduction from Graph Isomorphism provided by Mainkar's theorem \cite{Mainkar15} extend to characteristic 2?
\item \emph{A quantum Karp list.} Our reduction of QSAT to the independence number of a Lie algebra parallels the reduction of SAT to Independent Set. Can the principle that \tNLAs\ are graphs with superposed edges produce Lie-theoretic analogues of further classical $\mathsf{NP}$-complete graph problems, and thereby new natural $\QMAo$-complete problems? Given how scarce natural $\QMA$-complete problems outside of quantum information are,  further examples would be of interest.
\end{enumerate}

\medskip\noindent\textbf{Organization of the paper.}
Section~\ref{sec:lie} recalls \tNLAs, the Dani--Mainkar construction, and the supersymmetric interpretation of the Chevalley--Eilenberg complex. Section~\ref{sec:basic} introduces basic cohomology, relates it to independent sets and to the basic Laplacian, and identifies multi-qudit Hilbert spaces with basic cohomology. Section~\ref{sec:4} first reduces binary CSPs to independent sets as a warm-up, then constructs the dictionary between 2-local QSAT and basic cohomology, and proves $\QMAo$-hardness of the gapped independence number problem, as well as its $\QMA$-completeness for Lie algebras with a given clique partition. Section~\ref{sec:bch} removes the clique-partition assumption, proving $\PSPACE$-completeness of the basic cohomology problem and $\QMA$-completeness of its gapped version, with the application to nilmanifolds. Section~\ref{sec:linfty} extends the dictionary to QSAT instances of arbitrary locality using 2-step nilpotent $L_\infty$-algebras.

\section{$2$-step nilpotent Lie algebras and their Cohomology}\label{sec:lie}

This section collects the algebraic background used throughout the paper. We recall \tNLAs\ and their Chevalley--Eilenberg cohomology, introduce the Dani--Mainkar construction, which assigns a \tNLA\ to a graph, and explain how the Chevalley--Eilenberg complex can be read as a fermionic Fock space whose differential is a supercharge. Its purpose is to set up the common language in which graphs, Lie algebras and supersymmetric quantum mechanics are identified in the remainder of the paper. For clarity, when defining a Lie bracket, if its action on a particular pair of elements $x$ and $y$ is not stated or implicitly defined, we assume $[x,y]=0$.

\begin{mydef}
A (complex) {\it $2$-step nilpotent Lie algebra (\tNLA)} is a $\mathbb C$-vector space $\mathfrak g$ together with a linear map $[\,\, ,\,]:\mathfrak g \otimes \mathfrak g\to \mathfrak g$, called the {\it Lie bracket}, such that $[x,x]=0$ and $[x,[y,z]]=0$ for every $x,y,z\in \mathfrak g$.
\end{mydef}

\begin{example}
A \tNLA\ with identically zero Lie bracket is referred to as {\it abelian}. If $\mathfrak g$ is any \tNLA, the quotient $\mathfrak g/[\mathfrak g, \mathfrak g]$ is an abelian Lie algebra known as the {\it abelianization} of $\mathfrak g$.
\end{example}

\begin{example}
Consider the vector space $\mathfrak h_n$ spanned over $\mathbb C$ by linearly independent vectors $y_1,\ldots,y_{2n},z$ together with the Lie bracket $[\,\,,\,]$ such that $[y_i,y_{i+n}]=z$ for all $i\in \{1,\ldots,n\}$. The resulting \tNLA\ is known as the {\it Heisenberg Lie algebra} of dimension $2n+1$. 
\end{example}

\begin{mydef}
A {\it homomorphism} between two \tNLAs\ $(\mathfrak g_1,[\,,\,]_1)$ and $(\mathfrak g_2,[\,,\,]_2)$ is a $\mathbb C$-linear function $f:\mathfrak g_1\to \mathfrak g_2$ such that $[f(x),f(y)]_2=f([x,y]_1)$ for every $x,y \in \mathfrak g_1$. An invertible homomorphism is called an {\it isomorphism}. 
\end{mydef}

\begin{example}
Let $\pi:\mathfrak g\to \mathfrak g/[\mathfrak g,\mathfrak g]$ be the canonical projection of a \tNLA\ $\mathfrak g$ onto its abelianization. Then $\pi$ is a (surjective) homomorphism of \tNLAs.
\end{example}

\begin{mydef}
Let $G$ be a finite simple graph with vertex set $V(G)=\{1,\ldots,n\}$ and edge set $E(G)$. The (complex) {\it Dani-Mainkar Lie algebra of $G$} is the \tNLA\ $\mathcal L(G)$ defined as follows. The underlying  $\mathbb C$-vector space is spanned by vectors $x_i$ for each $i\in V(G)$ and $x_{i,j}$ for every $\{i,j\}\in E(G)$, $i<j$. The Lie bracket is the unique bilinear operation such that 
\begin{enumerate}[i)]
\item $[x_i,x_j]=x_{i,j}=-[x_j,x_i]$ whenever $\{i,j\}\in E(G)$, $i<j$, 
\item $[x_i,x_j]=0$ if $\{i,j\}\notin E(G)$, 
\item $[x_{i,j},y]=0$ whenever $\{i,j\}\in E(G)$ and $y\in \mathcal L(G)$. 
\end{enumerate}
\end{mydef}

\begin{example}
Let $K_2$ be the complete graph on two vertices. Then $\mathcal L(K_2)$ is the \tNLA\ whose underlying vector space is spanned by $x_1$, $x_2$ and $x_{1,2}$ and whose brackets are uniquely determined by setting $[x_1,x_2]=x_{1,2}$, $[x_1,x_{1,2}]=[x_2,x_{1,2}]=0$. Hence $\mathcal L(K_2)$ is isomorphic to the three-dimensional Heisenberg algebra $\mathfrak h_1$. More generally, if $K_n$ denotes the complete graph on $n$ vertices, then $\mathcal L(K_n)$ is the so-called {\it free \tNLA\ of dimension $n+\binom{n}{2}$} whose brackets are uniquely determined by setting $[x_i,x_j]=x_{i,j}$ whenever $1\le i<j\le n$.
\end{example}

\begin{rem}
A theorem of Mainkar \cite{Mainkar15} states that two finite simple graphs $G_1$, $G_2$ are isomorphic as graphs if and only if the corresponding Dani-Mainkar Lie algebras $\mathcal L(G_1)$, $\mathcal L(G_2)$ are isomorphic as Lie algebras. Roughly speaking, there is no loss of information in replacing a graph with its Dani-Mainkar Lie algebra. This theorem motivates us to think of general \tNLAs\ as generalized graphs. 
\end{rem}

\begin{rem} The direct sum of two
\tNLAs\ has a natural structure of \tNLA\ in which the brackets between elements of distinct direct summands are set to zero. Moreover, if $G_1+G_2$ denotes the disjoint union of two finite simple graphs $G_1$ and $G_2$, then $\mathcal L(G_1+G_2)=\mathcal L(G_1)\oplus \mathcal L(G_2)$.
\end{rem}

\begin{rem}
Let $\mathfrak g$ be a \tNLA\ and let $\mathfrak h$ be a subspace of $[\mathfrak g,\mathfrak g]$. Then $\mathfrak h$ is an ideal of $\mathfrak g$ (i.e.\ $[\mathfrak g,\mathfrak h]\subseteq \mathfrak h$) and the quotient Lie algebra $\mathfrak g/\mathfrak h$ is a \tNLA. 
\end{rem}

\begin{mydef}
Let $\mathfrak g$ be a \tNLA\ and let $\mathfrak g^\vee$ be the dual of the underlying vector space. The Chevalley-Eilenberg complex of $\mathfrak g$ is the full exterior algebra $\BigWedge^\bullet \mathfrak g^\vee$ equipped with a degree-one linear map (the Chevalley-Eilenberg differential) $Q:\BigWedge^\bullet \mathfrak g^\vee\to \BigWedge^{\bullet+1} \mathfrak g^\vee$ such that $Q(\alpha)(x,y)=\alpha([x,y])$ for every $\alpha\in \mathfrak g^\vee$ and every $x,y\in \mathfrak g$ and $Q(\alpha\wedge \beta)=Q(\alpha)\wedge \beta+(-1)^k\alpha\wedge Q(\beta)$ whenever $\alpha\in \BigWedge^k\mathfrak g^\vee$ and $\beta\in \BigWedge^\bullet \mathfrak g^\vee$. The  {\it cohomology} of $\mathfrak g$ is the graded vector space $H^\bullet(\mathfrak g)=\ker(Q)/{\rm im}(Q)$. The dimension of $H^k(\mathfrak g)$, the degree $k$ component of $H^\bullet(\mathfrak g)$, is referred to as the {\it $k$-th Betti number of $\mathfrak g$} and denoted by $b^k(\mathfrak g)$. 
\end{mydef}

\begin{rem} \label{rem:fermionic-chevalley-eilenberg-complex}
Let $\mathfrak g$ be a \tNLA\ and let $\{y_1,\ldots,y_b,z_1,\ldots,z_c\}$ be a basis of $\mathfrak g$ with respect to which the non-zero brackets are $[y_i,y_j]=\sum_{p=1}^c \gamma_{i,j}^p z_p$ for some structure constants $\gamma_{i,j}^p\in \mathbb C$. Let  $\{ \theta_1,\ldots,\theta_b,\varphi_1,\ldots,\varphi_c\}$ be the corresponding dual basis of $\mathfrak g^\vee$. Then the Chevalley-Eilenberg complex can be thought of as the space of polynomials in the fermionic variables $\theta_1,\ldots,\theta_b,\varphi_1,\ldots,\varphi_c$ (i.e.\ such that $\eta\xi=-\xi\eta$ whenever $\xi,\eta\in \{\theta_1,\ldots,\varphi_c\}$). Physically, $\BigWedge^\bullet \mathfrak g^\vee$ can be thought of as the Hilbert space generated by two species of identical fermions: $\theta_1,\ldots, \theta_b$ and $\varphi_1,\ldots,\varphi_c$. With respect to this basis, we can write
\begin{equation}
Q=\sum_{p=1}^c \sum_{1\le i<j\le b} \gamma_{i,j}^p \theta_i\theta_j \frac{\partial}{\partial \varphi_p}\,.
\end{equation}
Derivatives of skew-commuting variables are defined by commuting the variable being differentiated all the way to the left so that, for instance,
\begin{equation}
\frac{\partial}{\partial \theta_i}(\theta_1\cdots\theta_n)=(-1)^{i+1}\theta_1\cdots\theta_{i-1}\theta_{i+1}\cdots \theta_n\,.
\end{equation}
In other words, multiplication by $\theta_i$ creates the corresponding fermionic state while $\frac{\partial}{\partial \theta_i}$ annihilates it. Moreover, the choice of basis providing a metric, we can define the adjoint operator
\begin{equation}
Q^*=\sum_{p=1}^c \sum_{1\le i<j\le b} \overline\gamma_{i,j}^p\varphi_p \frac{\partial}{\partial \theta_j}\frac{\partial}{\partial \theta_i}\,.
\end{equation}
It is then straightforward to check that $Q$ and $Q^*$ define the structure of supersymmetric quantum mechanics (see e.g.\ \cite{Hori03} for a pedagogical account) on $\BigWedge^\bullet \mathfrak g^\vee$ so that, in particular, $Q^2=0=(Q^*)^2$. In this setting, $Q$ and $Q^*$ are interpreted as supercharges and the cohomology of $\mathfrak g$ is naturally identified with the zero-energy states of the Hamiltonian $H=\frac{1}{2}(QQ^*+Q^*Q)$.
\end{rem}

\begin{rem}\cite{ABGGLP}
The dimensions of the cohomology groups of Dani-Mainkar Lie algebras have a combinatorial interpretation as a weighted count of induced subgraphs of the corresponding graph. 
\end{rem}

\begin{example} The cohomology
$H^\bullet(\mathcal L(K_2))$ is concentrated in degrees 0,1,2, and 3 i.e.\ it vanishes outside this range of degrees. Let $\theta_1$, $\theta_2$, $\theta_{1,2}$ be dual to $x_1$, $x_2$, $x_{1,2}$, respectively. Then $H^0(\mathcal L(K_2))$ and $H^3(\mathcal L(K_2))$ are both one-dimensional, spanned by $1$ and $\theta_1 \theta_2 \theta_{1,2}$, respectively. $H^1(\mathcal L(K_2))$ and $H^2(\mathcal L(K_2))$ are both two-dimensional, spanned by $\{\theta_1,\theta_2\}$ and $\{\theta_1 \theta_{1,2},\theta_2 \theta_{1,2}\}$, respectively. 
\end{example}

\begin{rem}
Let $f:\mathfrak g_1\to \mathfrak g_2$ be a homomorphism of \tNLAs. The transpose map $f^\vee:\mathfrak g_2^\vee\to \mathfrak g_1^\vee$ induces a map $f^\vee:\BigWedge^\bullet\mathfrak  g_2^\vee\to \BigWedge^\bullet \mathfrak g_1^\vee$ that intertwines the action of the Chevalley-Eilenberg differentials and thus descends to a map $f^\bullet:H^\bullet(\mathfrak g_2)\to H^\bullet(\mathfrak g_1)$.
\end{rem}

\section{Basic Cohomology and Independent Sets}\label{sec:basic}

In this section we introduce basic cohomology, the part of the cohomology coming from the abelianization, together with the basic Laplacian whose kernel computes it, and define the independence number of a \tNLA. We recall that for Dani--Mainkar algebras basic cohomology counts independent sets, and show that the Hilbert space of $n$ qudits is the degree-$n$ basic cohomology of the Dani--Mainkar algebra of a disjoint union of cliques. These are the two ingredients of the dictionary constructed in Section~\ref{sec:4}.

\begin{mydef}
Let $\mathfrak g$ be a \tNLA\ and let  $\pi:\mathfrak g\to \mathfrak g/[\mathfrak g,\mathfrak g]$ be the canonical projection onto its abelianization. The {\it basic cohomology} of $\mathfrak g$ is the graded vector space $H^\bullet_B(\mathfrak g)$ defined as the image of the graded linear map $\pi^\bullet:H^\bullet(\mathfrak g/[\mathfrak g,\mathfrak g])\to H^\bullet(\mathfrak g)$. We denote by $\alpha(\mathfrak g)$ the {\it independence number} of $\mathfrak g$ i.e.\ the largest integer $k$ such that $H^k_B(\mathfrak g)\neq 0$.
\end{mydef}

\begin{rem}\label{rem:nilmanifolds} 
Consider a \tNLA\ $\mathfrak h$ over the real numbers with basis $\{y_1,\ldots,y_b,z_1,\ldots,z_c\}$ and brackets $[y_i,y_j]=\sum_{k=1}^c \gamma_{i,j}^k z_k$ with rational coefficients $\gamma_{i,j}^k$. Due to a theorem of Malcev (see e.g.\ \cite{CorwinGreenleaf90}), $\mathfrak h$ exponentiates to a Lie group ${\rm Lie}(\mathfrak h)$ equipped with a discrete cocompact subgroup $\Gamma$ so that $M={\rm Lie}(\mathfrak h)/\Gamma$ is a 2-step compact nilmanifold. Topologically, $M$ is a bundle of $c$-dimensional tori over a $b$-dimensional torus base. By a Theorem of Nomizu \cite{Nomizu54}, the de Rham cohomology of $M$ is isomorphic to the cohomology $H^\bullet(\mathfrak h)$ with $H^\bullet_B(\mathfrak h)$ representing cohomology classes pulled back from the base of the bundle. This justifies the terminology ``basic'' as these classes are precisely those that come from the base of this bundle. 
\end{rem}

\begin{rem}\label{rem:basic-cohomology-quotient}
Let $W=[\mathfrak g,\mathfrak g]$ and $V=\mathfrak g/W$. Furthermore, let $\beta:\BigWedge^2 V\to W$
be the natural map induced by the Lie bracket and let $\beta^\vee$ be its transpose. Then we have a canonical identification of $H_B^\bullet(\mathfrak g)$ with the quotient of $\BigWedge^\bullet V^\vee$ by the ideal generated by $\beta^\vee(W^\vee)$. This implies the following result.
\end{rem}

\begin{prop}[\cite{AGGHK2}]\label{prop:independent-sets-and-basic-cohomology}
Let $G$ be a finite simple graph. Then, the number of independent subsets of size $k$ of $V(G)$ is equal to the dimension of $H_B^k(\mathcal L(G))$. In particular, the independence number of $G$ is equal to the independence number of $\mathcal L(G)$.
\end{prop}

\begin{rem}
A different approach to independent sets of graphs using finite dimensional fermionic systems is given in \cite{Rayudu24}, where an additional hopping Hamiltonian is introduced and studied on a Hilbert space naturally identified with our $H_B^k(\mathcal L(G))$. 
\end{rem}

\begin{rem}\label{rem:basic-laplacian-kernel}
In the interpretation of Remark \ref{rem:fermionic-chevalley-eilenberg-complex}, the basic cohomology can be interpreted as the kernel of the {\it basic Laplacian} i.e.\ the restriction $\Delta_B$ of the full Laplacian $\Delta=QQ^*+Q^*Q$ to polynomials in the $\theta$ variables only. Physically, the elements of the basic cohomology are special zero-energy states in which only one of the two species of fermions (those labeled by the $\theta_i$ variables) is excited. In formulas, the basic Laplacian can be written as
\begin{equation}\label{eq:basic-laplacian}
\Delta_B=\sum_{p=1}^c \sum_{1\le i<j\le b}\sum_{1\le r<s\le b}\gamma_{r,s}^p \overline\gamma_{i,j}^p \theta_r \theta_s \frac{\partial}{\partial \theta_j}\frac{\partial}{\partial \theta_i}
\end{equation}
and the basic cohomology is isomorphic to the kernel of $\Delta_B$. In particular, while $\Delta$ and $\Delta_B$ do depend on the choice of basis $\{y_1,\ldots,y_b,z_1,\ldots,z_c\}$ for $\mathfrak g$, the nullities of $\Delta$ and $\Delta_B$ do not.
\end{rem}

\begin{lem}\label{lem:intersection-of-laplacian-kernels}
Let $\mathfrak g$ be a \tNLA\ with basis $\{y_1,\ldots,y_b,z_1,\ldots,z_c\}$ and relations $[y_i,y_j]=\sum_{k=1}^c \gamma_{i,j}^k z_k$. Let $\mathfrak h_2={\rm span}(z_1,\ldots,z_r)$ and $\mathfrak h_1={\rm span}(z_{r+1},\ldots,z_c)$ for some $r\in \{1,\ldots,c-1\}$. If for each $i\in\{1,2\}$ we denote by $\Delta_{B,i}$ the basic Laplacian of $\mathfrak g/\mathfrak h_i$ then
\begin{equation}\label{eq:intersection-of-laplacian-kernels}
    H_B^\bullet(\mathfrak g)\cong \ker(\Delta_{B,1})\cap \ker(\Delta_{B,2})\,.
    \end{equation}
\end{lem}
\begin{proof}
Let $\{\theta_1,\ldots,\theta_b,\varphi_1,\ldots,\varphi_c\}$ be the dual basis of $\{y_1,\ldots,y_b,z_1,\ldots,z_c\}$. Then the adjoint Chevalley-Eilenberg differential decomposes as $Q^*=Q_1^*+Q_2^*$ where
\begin{equation}
Q^*_1=\sum_{p=1}^r \sum_{1\le i<j\le b} \overline\gamma_{i,j}^p\varphi_p \frac{\partial}{\partial \theta_j}\frac{\partial}{\partial \theta_i}
\end{equation}
and
\begin{equation}
Q^*_2=\sum_{p=r+1}^c \sum_{1\le i<j\le b} \overline\gamma_{i,j}^p\varphi_p \frac{\partial}{\partial \theta_j}\frac{\partial}{\partial \theta_i}\,.
\end{equation}
Similarly, $Q=Q_1+Q_2$ so that $\Delta_{B,i}=Q_iQ_i^*$ for each $i\in \{1,2\}$. Notice that $\Delta_B$, $\Delta_{B,1}$ and $\Delta_{B,2}$ all act on the space of skew-symmetric polynomials in the variables $\theta_1,\ldots,\theta_b$ so that the intersection in \eqref{eq:intersection-of-laplacian-kernels} is well defined. Moreover, 
\begin{equation}\Delta_B=\Delta_{B,1}+\Delta_{B,2}+Q_1Q_2^*+Q_2Q_1^*
\end{equation}
and thus a polynomial $f(\theta_1,\ldots,\theta_b)$ is in the kernel of $\Delta_B$ if and only if 
\begin{equation}
0=||Q^*f||^2=||Q_1^*f||^2+||Q_2^*f||^2+2{\rm Re}(Q_1^*f,Q_2^*f)\,.
\end{equation}
Here $(-,-)$ denotes the natural inner product diagonalized by monomials in the variables $\theta_1,\ldots,\theta_b,\varphi_1,\ldots,\varphi_c$ and $||\,-\,||$ the corresponding norm. Since $Q_1^*f$ is a polynomial of degree 1 in the variables $\varphi_1,\ldots,\varphi_r$ while $Q_2^*f$ is of degree 1 in the variables $\varphi_{r+1},\ldots,\varphi_c$, then $(Q_1^*f,Q_2^*f)=0$ and thus $f$ is in $\ker(\Delta_B)$ if and only if it is in both $\ker(\Delta_{B,1})$ and $\ker(\Delta_{B,2})$. Taking Remark \ref{rem:basic-laplacian-kernel} into account, we thus obtain \eqref{eq:intersection-of-laplacian-kernels}.
\end{proof}

\begin{example}
The basic cohomology of $\mathcal L(K_2)$ is concentrated in degree 0 and 1. Moreover, $H_B^k(\mathcal L(K_2))\cong H^k(\mathcal L(K_2))$ for $k=0,1$. Notice that $\theta_1 \theta_2$ is non-zero in $H^\bullet(\mathcal L(K_2)/[\mathcal L(K_2),\mathcal L(K_2)])$ (because the corresponding Chevalley-Eilenberg differential vanishes identically) while its image under $\pi^\bullet$ vanishes in cohomology since $\pi^\bullet(\theta_1 \theta_2)=Q(\theta_{1,2})$. Hence $\pi^\bullet$ is, in general, neither surjective nor injective.
\end{example}

\begin{prop}\label{prop:qudit-hilbert-space}
The Hilbert space of a system of $n$ qu-$d$-its of dimensions $d_1,\ldots,d_n$ is canonically isomorphic to the $n$-th basic cohomology of $\mathcal L(K_{d_1}+\cdots+K_{d_n})$. 
\end{prop}

\begin{proof} Suppose $V(K_{d_1})=\{1,\ldots,d_1\}$, $V(K_{d_2})=\{d_1+1,\ldots,d_1+d_2\}$, \ldots, $V(K_{d_n})=\{d_1+\cdots+d_{n-1}+1,\ldots, d_1+\cdots+d_n\}$.
By Proposition \ref{prop:independent-sets-and-basic-cohomology}, the $n$-th basic cohomology of $\mathcal L(K_{d_1}+\ldots+K_{d_n})$ is naturally labeled by independent sets of $K_{d_1}+\ldots+K_{d_n}$ i.e.\ by a choice of a vertex from each connected component: $i_1,d_1+i_2,\ldots,d_1+\cdots+d_{n-1}+i_n$ with $1\le i_p\le d_p$ for each $p\in\{1,\ldots,n\}$. The desired correspondence becomes manifest if we label the vector associated with such an independent set by $\ket{ i_{1}-1,\ldots,i_n-1}$\,.    

\end{proof}

\begin{example}
Let us illustrate Proposition \ref{prop:qudit-hilbert-space} in the case of $n$ qubits. Let us denote fermions labeled by vertices of $nK_2$ as $\theta_0^1, \theta_1^1,\ldots,\theta_0^n,\theta_1^n$. Then \eqref{eq:basic-laplacian} specializes to
\begin{equation}
\Delta_B = \sum_{p=1}^n \theta_0^p\theta_1^p \frac{\partial}{\partial \theta_1^p} \frac{\partial}{\partial \theta_0^p}
\end{equation} 
whose kernel in degree $n$ is spanned by monomials of the form $\theta_{i_1}^1\theta_{i_2}^2\cdots \theta_{i_n}^n$ with $i_1,\ldots,i_n\in \{0,1\}$.
\end{example}

\section{The 2-local Quantum Satisfiability Problem}\label{sec:4}

This section contains the core of the paper, the dictionary between 2-local QSAT on qudits and basic cohomology. After a classical warm-up reducing binary CSPs to independent sets, we prove the Dictionary Theorem (Theorem~\ref{thm:two-qsat-basic-cohomology}), which encodes each clause of a QSAT instance as a superposition of edges. We then show that spectral gaps transfer from the QSAT Hamiltonian to the basic Laplacian, which yields $\QMAo$-hardness of the gapped independence number problem (Theorem~\ref{thm:gapped-hardness}) and its $\QMA$-completeness for Lie algebras with a given clique partition (Corollary~\ref{cor:QMA}).

We begin by showing how to reduce $2$-CSPs\footnote{We consider quantum $2$-SAT on \emph{qudits}. Classically, the generalization of SAT to variables with larger domains is called CSP (constraint satisfaction problem).} to the independence number.
An instance of $2$-CSP consists of variables $x_1,\dots, x_n$ with finite domains $D_1,\dots, D_n$, and constraints for each pair of variables as a list of forbidden pairs.
The instance is satisfiable if there exists an assignment $(x_1,\dots, x_n)\in D_1\times\dotsm \times D_n$ without any forbidden pairs.

\begin{prop}\label{prop:binary-csp-independent-sets}
Let $I$ be an instance of 2-CSP on $n$ variables with domain sizes $d_1,\ldots,d_n\ge 2$ and binary constraints on pairs of distinct variables. Then there exists a graph $G_I$ whose vertices are partitioned into cliques of sizes $d_1,\ldots,d_n$ such that $I$ is satisfiable if and only if $\alpha(G_I)=n$. Conversely, given a graph $G$ with such a partition, there exists an instance $I_G$ of 2-CSP with the same domain sizes such that $\alpha(G)=n$ if and only if $I_G$ is satisfiable.
\end{prop}

\begin{proof}
Let $G_0 = K_{d_1}+\dotsm+K_{d_n}$ be the disjoint union of $n$ complete graphs, labeling the vertices of $K_{d_i}$ by $(i, a)$ with $a\in D_i$.
Then each independent set of size $n$ of $G_0$ corresponds to an assignment to the variables with all $x_i \in D_i$.
To construct $G_I$ from $G_0$, add edges between $(i,a)$ and $(j,b)$ if $(a,b)$ is a forbidden assignment for variables $(x_i,x_j)$.
Hence, the independent sets of $G_I$ of size $n$ correspond to the satisfying assignments of $I$.

Conversely, we construct a $2$-CSP $I_G$ by introducing a variable $x_i$ with domain $[d_i]$ for each clique of size $d_i$. For each edge between vertices $a$ and $b$ of cliques $i\ne j$, add a constraint that forbids the assignment $(a,b)$ to $(x_i,x_j)$.
\end{proof}

\begin{rem}
A particular case of Proposition \ref{prop:binary-csp-independent-sets} is when $I$ is an instance of 2-SAT on $n$ bits. Then there exists a graph $G_I$ with a perfect matching of size $n$ such that $I$ is satisfiable if and only if $\alpha(G_I)=n$. This can be seen directly by writing $I$ as CNF instance of 2-SAT on variables $\sigma_1,\ldots,\sigma_n$. Let $V(G_I)=\{1,\ldots,2n\}$ with $2i-1$  representing the positive literal $\sigma_i$ and $2i$ representing the negative literal $\overline \sigma_i$. Let $E(G_I)$ contain the perfect matching $\{1,2\},\{3,4\},\ldots,\{2n-1,2n\}$. This ensures that independent sets of $G_I$ of size $n$ are of the form $\{1+\varepsilon_1,3+\varepsilon_2,\ldots,2n-1+\varepsilon_n\}$ with $\varepsilon_i\in\{0,1\}$ for each $i\in\{1,\ldots,n\}$. In addition to these basic edges, for each clause $C$ of $I$ we add the edge: $\{2i,2j\}$ if $C=\sigma_i\vee\sigma_j$; $\{2i-1,2j\}$ if $C=\overline \sigma_i\vee \sigma_j$; $\{2i,2j-1\}$ if $C=\sigma_i\vee \overline \sigma_j$; $\{2i-1,2j-1\}$ if $C=\overline\sigma_i\vee \overline \sigma_j$. Then there is a canonical bijective correspondence between satisfying assignments in $\{\top,\bot\}^n$ and independent sets in $G_I$ of size $n$ given by $(\varepsilon_1',\ldots,\varepsilon_n')$ where $\varepsilon_i'=\top$ if $\varepsilon_i=0$ and $\varepsilon_i'=\bot$ if $\varepsilon_i=1$. Conversely, let $G$ be a graph with a perfect matching of size $n$. Then there exists an instance $I_G$ of 2-SAT on $n$ bits such that $\alpha(G)= n$ if and only if $I_G$ is satisfiable.  Assume $V(G)=\{1,\ldots,2n\}$ and that the perfect matching is $\{1,2\},\{3,4\},\ldots,\{2n-1,2n\}$. Then, for each $\{p,q\}\in E(G)$ not in the perfect matching, construct an instance $I_G$ with clauses: $\sigma_i\vee \sigma_j$ if $p=2i$ and $q=2j$;  $\overline \sigma_i\vee \sigma_j$ if $p=2i-1$ and $q=2j$; $\sigma_i\vee \overline \sigma_j$ if $p=2i$ and $q=2j-1$; $\overline \sigma_i\vee \overline \sigma_j$ if $p=2i-1$ and $q=2j-1$. 
\end{rem}

\begin{rem}
To generalize the Boolean case ($d_1=\cdots=d_n=2$) of Proposition \ref{prop:binary-csp-independent-sets} to instances of 2-QSAT on qubits, we need to replace graphs with \tNLAs. Correspondingly, we propose the following generalization of the notion of perfect matching to the context of arbitrary \tNLAs. We say that a \tNLA\ $\mathfrak g$ has a {\it perfect matching} if there exists a subspace $\mathfrak h\subseteq [\mathfrak g,\mathfrak g]$ such that $\mathfrak g/\mathfrak h$ is isomorphic to $\mathcal L(nK_2)$. To handle more general instances of 2-QSAT on arbitrary qu-$d$-its we need a Lie algebra notion that in the Dani-Mainkar case reduces to a spanning subgraph isomorphic to $K_{d_1}+\cdots+K_{d_n}$. In this case, if $\mathfrak h$ is the ideal generated by the edges not in this subgraph then $\mathcal L(G)/\mathfrak h\cong \mathcal L(K_{d_1}+\cdots+K_{d_n})$. Conversely, suppose that $\mathfrak h$ is a subspace of $[\mathcal L(G),\mathcal L(G)]$ such that $\mathcal L(G)/\mathfrak h$ is isomorphic to $\mathcal L(K_{d_1}+\cdots+K_{d_n})$. This induces an isomorphism
\[
f:H^1(\mathcal L (K_{d_1}))\oplus \cdots\oplus H^1(\mathcal L(K_{d_n}))\to H^1(\mathcal L(G))
\]
With respect to the natural bases (written in terms of a fixed ordering of the vertices) the matrix representative $A$ of $f$ decomposes as
\[
\det(A)=\sum_\pi \pm \prod_{i=1}^n \det(A_{i,\pi})
\]
where $\pi$ ranges over all ordered partitions of $V(G)$ into subsets $S_1,\ldots,S_n$ with $|S_i|=d_i$ and $A_{i,\pi}$ is obtained from $A$ by removing the columns not in the $H^1(\mathcal L(K_{d_i}))$ block and the rows not labeled by $S_i$. Since $\det(A)\neq 0$, then there exists $\pi$ such that $\det(A_{i,\pi})\neq 0$ for all $i$. With respect to such a partition $\pi$, $f$ induces a natural isomorphism between $H^1(\mathcal L(K_{d_i}))$ and $H^1(\mathcal L(G[S_i]))$. In particular the image of $\BigWedge^2H^1(\mathcal L(G[S_i]))$ under the cup product is the zero subspace of $H^2(\mathcal L(G[S_i]))$, from which it easily follows that $\mathcal L(G[S_i])$ is isomorphic to $\mathcal L(K_{d_i})$.
\end{rem}

\begin{mydef}
Let $d_1,\ldots,d_n$ be integers greater than one. A \tNLA\ $\mathfrak g$ has a {\it $(d_1,\ldots,d_n)$ clique partition} if there exists a subspace $\mathfrak h\subseteq [\mathfrak g,\mathfrak g]$ such that $\mathfrak g/\mathfrak h$ is isomorphic to $\mathcal L(K_{d_1}+\cdots+K_{d_n})$.
\end{mydef}

\begin{rem}
Let $\mathfrak g$ be a \tNLA\ with a $(d_1,\ldots,d_n)$ clique partition. Since, by Proposition \ref{prop:independent-sets-and-basic-cohomology}, $\mathcal L(K_{d_1}+\cdots+K_{d_n})$ has independence number $n$, then $\alpha(\mathfrak g)\le n$. 
\end{rem}

\begin{theorem}[Dictionary theorem]\label{thm:two-qsat-basic-cohomology}
Let $I$ be an instance of (strictly 2-local) 2-QSAT on $n$ qu-$d$-its of dimensions $d_1,\ldots,d_n$. Then there exists a \tNLA\ $\mathfrak g_I$ with a $(d_1,\ldots,d_n)$ clique partition such that $H^n_B(\mathfrak g_I)$ is canonically isomorphic to the space of zero energy states for the Hamiltonian defined by $I$. In particular, $I$ is satisfiable if and only if $\alpha(\mathfrak g_I)=n$. 
\end{theorem}

\begin{proof}
Let the Hamiltonian of the instance $I$ be $H=\sum_{p=1}^N H_p$ with each $H_p$ of the form $\ket{\psi^p}\bra{\psi^p}\otimes {\rm Id}_p$, where $\ket{\psi^p}\bra{\psi^p}$ is a 2-local rank 1 projector on qu-$d$-its $p',p''$ with $p'<p''$ and ${\rm Id}_p$ acts as the identity on the remaining $n-2$ qu-$d$-its. Expanding each qu-$d$-it with respect to a fixed basis $\ket{0},\ldots,\ket{d_l-1}$, we write $\ket{\psi^p}=\sum_{i=0}^{d_{p'}-1}\sum_{j=0}^{d_{p''}-1} \psi^p_{i,j}\ket{i,j}_{p',p''}$.

Consider the \tNLA\ $\mathfrak g_I$ defined as follows. Let $V$ be spanned by the $y_i^l$ and let $Z$ be spanned by the $z_{j,k}^l$ for every $l\in\{1,\ldots,n\}$, $i,j,k\in\{0,\ldots,d_l-1\}$, $j<k$, as well as $z_p$ for each $p=1,\ldots,N$.  Let the Lie bracket be the linear map $\BigWedge^2 V\to Z$ such that $[y_i^l,y_j^l]=z_{i,j}^l$ whenever  $l=1,\ldots,n$, $i,j\in\{0,\ldots,d_l-1\}$, $i<j$, as well as by
\begin{equation}\label{eq:qsat-bracket}
[y_i^l,y_j^k]=\sum_{p=1}^N\epsilon(l,k;p)\psi_{i,j}^p z_p\,,
\end{equation}
where $\epsilon(l,k;p)=1$ if $p'=l<k=p''$ and $\epsilon(l,k;p)=0$ otherwise. Let the vector space underlying $\mathfrak g_I$ be $V\oplus [V,V]$. If $\mathfrak h$ is spanned by $[y_i^l, y_j^k ]$ whenever $l<k$, then $\mathfrak g_I/\mathfrak h$ is canonically isomorphic to $\mathcal L(K_{d_1}+\cdots+K_{d_n})$ showing that $\mathfrak g_I$ has $(d_1,\ldots,d_n)$ clique partition. 

Let $\theta_i^l$, $\varphi_{i,j}^l$, and $\varphi_p$ be variables dual to $y_i^l$, $z_{i,j}^l$, and $z_p$ respectively. Here $[V,V]$ is thought of as a subspace of $Z$ with the inner product with respect to which the $z_{i,j}^l$, and $z_p$ are orthonormal. Then the basic Laplacian of $\mathfrak g_I$ is $\Delta_B=\Delta_{B,1}+\Delta_{B,2}$ where
\begin{equation}\label{eq:clique-laplacian}
\Delta_{B,1}=\sum_{l=1}^n\sum_{0\le i<j\le d_{l}-1} \theta_i^l \theta_j^l \frac{\partial}{\partial \theta_j^l} \frac{\partial}{\partial \theta_i^l}\,,
\end{equation}
and
\begin{equation}\label{eq:constraint-laplacian}
\Delta_{B,2}=\sum_{p=1}^N \sum_{i,r=0}^{d_{p'}-1}\sum_{j,s=0}^{d_{p''}-1} \psi_{r,s}^p\overline\psi_{i,j}^p \theta_r^{p'}\theta_s^{p''} \frac{\partial}{\partial \theta_j^{p''}}\frac{\partial}{\partial \theta_i^{p'}}\,.
\end{equation}
It follows from Lemma \ref{lem:intersection-of-laplacian-kernels} that $H_B^\bullet(\mathfrak g_I)$ is canonically isomorphic to the kernel of $\Delta_{B,2}$ acting on the kernel of $\Delta_{B,1}$. On the other hand, combining Remark \ref{rem:basic-laplacian-kernel} and Proposition \ref{prop:qudit-hilbert-space}, the degree $n$ component of $\ker(\Delta_{B,1})$ is canonically identified with the Hilbert space of qu-$d$-its underlying the given instance $I$ of 2-QSAT. Through this identification,
\begin{align*}
\ket{\psi^p}\bra{\psi^p}&=\sum_{i,r=0}^{d_{p'}-1}\sum_{j,s=0}^{d_{p''}-1}\psi^p_{r,s}\overline\psi_{i,j}^p\ket{r,s}_{p',p''}\bra{i,j}_{p',p''}\\
& = \sum_{i,r=0}^{d_{p'}-1}\sum_{j,s=0}^{d_{p''}-1} \psi_{r,s}^p\overline\psi_{i,j}^p \theta_r^{p'}\theta_s^{p''} \frac{\partial}{\partial \theta_j^{p''}}\frac{\partial}{\partial \theta_i^{p'}}
\end{align*}
showing that $H$ is identical to the restriction of $\Delta_{B,2}$ to the degree $n$ component of $\ker(\Delta_{B,1})$. In particular, $H$ admits a zero-energy state if and only if  $\alpha(\mathfrak g_I)=n$. 
\end{proof}

\begin{rem}\label{rem:commuting-laplacians}
The operators $\Delta_{B,1}$ and $\Delta_{B,2}$ as in, respectively, \eqref{eq:clique-laplacian} and \eqref{eq:constraint-laplacian} commute. To see this, let $F_p$ be the operator diagonalized by monomials in the $\theta$s with eigenvalues given by the degree in the variables $\theta_\bullet^p$. If $\ket{\psi}$ is an eigenvector for each of the $F_p$ (that is a homogeneous polynomial in each of the $\theta_\bullet^p$ variables), then 
\begin{equation}
\Delta_{B,1}\ket{\psi} = \sum_{p=1}^n \binom{F_p}{2} \ket{\psi}\,.
\end{equation}
The result then follows since $\Delta_{B,2}$ commutes with each $F_p$.

\end{rem}

\begin{cor}
Let $I$ be an instance of (strictly 2-local) 2-QSAT whose weighted interaction graph has a weighted system of distinct representatives. Then $\alpha(\mathfrak g_I)=n$.
\end{cor}

\begin{proof}
Combine Theorem \ref{thm:two-qsat-basic-cohomology} with \cite{AGR}.
\end{proof}

\begin{mydef}[Lie Algebra Gapped Independence Number Problem] Let $\mathfrak g$ be a \tNLA\ with basis $\{y_1,\dots,y_b,z_1,\dots,z_c\}$ and brackets $[y_i,y_j] = \sum_{k=1}^c \gamma_{i,j}^k z_k$. Fix a function $g:\mathbb N\to \mathbb Q_{>0}$ such that $g(n)\ge \frac{1}{{\rm poly}(n)}$. The task is to decide whether $H^n_B(\mathfrak g)\neq 0$ (YES case) or whether the minimum eigenvalue of the basic Laplacian of $\mathfrak g$ restricted to degree $n$ states is at least $g(n)$ (NO case).
\end{mydef}

\begin{rem}
Since the basic cohomology is generated in degree one, its degree $n$ component is nonvanishing if and only if the independence number is at least $n$. On the other hand, in presence of a $(d_1,\ldots,d_n)$ clique partition, the independence number is at most $n$. On those instances, the YES condition is equivalent to $\alpha(\mathfrak g)=n$.
\end{rem}

\begin{theorem}\label{thm:gapped-hardness}
The Lie Algebra Gapped Independence Number Problem is $\QMAo$-hard for fixed inverse-polynomial threshold $g$.
\end{theorem}

\begin{proof}
Fix $h:\mathbb N\to \mathbb Q_{>0}$ such that $h(n)\ge \frac{1}{{\rm poly}(n)}$. Let $H$ be the Hamiltonian of an instance $I$ of 2-QSAT on $n$ qu-$d$-its of dimension $d_1,\ldots, d_n$ and let $\mathfrak g_I$ be the \tNLA\ with $(d_1,\ldots,d_n)$ clique partition as in Theorem \ref{thm:two-qsat-basic-cohomology}. If $H$ has an energy-zero ground state, then it follows from Theorem \ref{thm:two-qsat-basic-cohomology} that $\alpha(\mathfrak g_I)=n$. On the other hand, suppose that $\bra{\psi}H\ket{\psi}\ge h(n)$ for every 2-QSAT state $\ket{\psi}$. Hence, under the correspondence between 2-QSAT states and polynomials of degree $n$ in $\ker(\Delta_{B,1})$, $\bra{\psi}\Delta_{B,2}\ket{\psi}\ge h(n)$ whenever $\Delta_{B,1}\ket{\psi}=0$. Let $\ket{\psi_i}$ be an orthonormal basis of eigenvectors for $\Delta_{B,1}$ on degree $n$ states, so that $\Delta_{B,1}\ket{\psi_i}=\lambda_i\ket{\psi_i}$ for all $i$. Since the least positive eigenvalue of $\Delta_{B,1}$ is 1, we may assume that $\lambda_1=\cdots=\lambda_r=0$ and $1\le \lambda_i$ for all $i\ge r+1$. By Remark \ref{rem:commuting-laplacians} we may assume the $\ket{\psi_i}$ also diagonalize $\Delta_{B,2}$. If $\ket{\psi}=\sum_i a_i\ket{\psi_i}$ is a state normalized so that $\sum_i |a_i|^2=1$ then
\begin{align}
\bra{\psi} \Delta_B\ket{\psi}&=\sum_i |a_i|^2 \bra{\psi_i}\Delta_B\ket{\psi_i}\\
& =\sum_{i} |a_i|^2 (\bra{\psi_i}\Delta_{B,1}\ket{\psi_i}+\bra{\psi_i}\Delta_{B,2}\ket{\psi_i}   )\\
& \ge \sum_{i=1}^r |a_i|^2 h(n) + \sum_{i\ge r+1} |a_i|^2 \lambda_i\,.
\end{align}
Hence, on NO instances of $2$-QSAT, the minimum eigenvalue of $\Delta_B$ restricted to degree $n$ states is greater than or equal to the minimum of $1$ and of the smallest eigenvalue of $H$. Therefore, if $H$ is gapped by $\frac{1}{{\rm poly}(n)}$ so is $\Delta_B$. The hardness result then follows from \cite{eldarQuantumSATQutritCinquit2008}.\footnote{See also \cite{RGN} for smaller local dimensions.}
\end{proof}

\begin{cor}\label{cor:QMA}
Let $\mathfrak g$ be a \tNLA\ with a given $(d_1,\ldots,d_n)$ clique partition and orthonormal basis $y_1,\ldots,y_{d_1-1},\ldots,y_{d_1+\cdots+d_n},z_1,\ldots, z_c$ adapted to it. In the notation of the proof of Theorem \ref{thm:two-qsat-basic-cohomology}, the degree $n$ component of $\ker(\Delta_{B,1})$ can be identified with the Hilbert space of $n$ qudits. The compression of $\Delta_B$ to this space defines a Hamiltonian $H_{\mathfrak g}$. Hence the restriction of the Gapped Independence Number Problem to Lie algebras $\mathfrak g$ such that $H_{\mathfrak g}$ has polynomially bounded norm is $\QMA$-complete.
\end{cor}

\begin{proof}
Since $H_\mathfrak g$ is the compression of $\Delta_B$ to $\ker(\Delta_{B,1})$, then its minimum eigenvalue is the minimum of $\bra{\psi}\Delta_B\ket{\psi}$ over all unit vectors in $\ker(\Delta_{B,1})$ which is greater than or equal to the same minimum taken over unrestricted unit vector i.e.\ the minimum eigenvalue of $\Delta_B$. Hence compression preserves NO cases. In the given adapted coordinates, $\ker(\Delta_{B,1})$ is precisely consisting of states in which at most one fermion per clique is excited. By Lemma \ref{lem:intersection-of-laplacian-kernels}, $\ker(\Delta_B)$ is contained in $\ker(\Delta_{B,1})$ so that every YES instance defines a ground state of $H_\mathfrak g$. Note that $H_\mathfrak g$ is automatically $2$-local since terms of the form $\theta_r\theta_s\partial_j\partial_i$ survive compression only when they create fermions supported on the same two sites from which they removed them. Containment in $\QMA$ is standard. Hardness follows from Theorem~\ref{thm:gapped-hardness} and $\QMA=\QMAo$ \cites{GR,LV26}.
\end{proof}

\section{The basic cohomology problem for \tNLAs}\label{sec:bch}

The previous section gave a direct correspondence between basic cohomology of $2$-step nilpotent Lie algebras and quantum $2$-SAT.
However, mapping the basic cohomology back to quantum $2$-SAT required a $(d_1,\ldots,d_n)$ clique partition, which is not necessarily a natural assumption for \tNLAs.
This section removes that assumption, formally defines the basic cohomology problem (Definition \ref{def:bch}) and its gapped version (Definition \ref{def:gappedBCH}), and determines the complexity of basic cohomology for arbitrary \tNLAs\ given by a bracket table. We prove that deciding non-vanishing of basic cohomology is $\PSPACE$-complete without a promise gap (Theorem~\ref{thm:PSPACE}), also over $\Q$ by a realification argument, and deduce the corresponding statement for compact 2-step nilmanifolds. We then show that the gapped version of the problem is $\QMA$-complete (Theorem~\ref{thm:GapBCH}).

\begin{mydef}[Basic cohomology problem for \tNLAs]\label{def:bch}
   Let $\K \subset \C$ be an efficiently computable subfield.
   Define the language $\BCH^{\K}$ as follows:
   \begin{itemize}
      \item \textbf{Input:} A \tNLA\ $\frakg=V\oplus[V,V]$ defined by the bracket table $[y_i,y_j]=\sum_{k=1}^c\gamma_{i,j}^k z_k$ with $\gamma_{i,j}^k\in\K$, and $n\in\N$. The $y_i$ and $z_k$ form orthonormal bases of $V$ and $Z$, respectively, with $[V,V]\subseteq Z$.
      \item \textbf{Yes:} $\ker(\Delta_B^n)\ne 0$, where $\Delta_B$ is defined as in \eqref{eq:basic-laplacian}, and $\Delta_B^n$ is the restriction to polynomials of degree $n$.
   \end{itemize}
\end{mydef}

\begin{lem}
   The Laplacian of a \tNLA\ $\frakg$ with basis $\{y_1,\dots,y_b,z_1,\dots,z_c\}$
   is $O(c^2 b^4)$-sparse.
\end{lem}
\begin{proof}
   Let $B=\{ \theta_1,\ldots,\theta_b,\varphi_1,\ldots,\varphi_c\}$ be the corresponding dual basis of $\mathfrak g^\vee$.
   Define the Hilbert space $\Hil$ as the span of ordered monomials
   \begin{equation}
      \Hil = \Span\left\{\ket{\alpha}\ \middle|\  \alpha = {\textstyle\prod_{j=1}^b \theta_j^{d_j}\prod_{j=1}^c\varphi_j^{e_j}, d\in\{0,1\}^b, e\in\{0,1\}^c}\right\}
   \end{equation}
   with inner product $\braket{\alpha|\beta} = 1$ if $\alpha=\beta$ (symbolically) and $0$ otherwise.
   We also allow unordered monomials in kets, with $\ket{\alpha} = -\ket{\alpha'}$ when $\alpha'$ is obtained from $\alpha$ by swapping two adjacent variables.
   Recall 
   \begin{equation}\label{eq:supercharge-and-adjoint}
   Q=\sum_{k=1}^c \sum_{1\le i<j\le b} \gamma_{i,j}^k \theta_i\theta_j \frac{\partial}{\partial \varphi_k}, \quad
   Q^*=\sum_{k=1}^c \sum_{1\le i<j\le b} \overline\gamma_{i,j}^k\varphi_k \frac{\partial}{\partial \theta_j}\frac{\partial}{\partial \theta_i}\,.
   \end{equation}
   On our monomial basis, the operators $\eta, \partial_{\eta}$ ($\eta\in B$) act as $\eta\ket{\alpha} = \ket{\eta\alpha}$ and $\partial_\eta\ket{\eta\alpha} = \ket{\alpha}$ when $\deg_\eta(\alpha)=0$.
   Note that $\eta\ket{\alpha}=0$ if $\deg_\eta(\alpha) \ne 0$ and $\partial_\eta\ket{\alpha}=0$ if $\deg_\eta(\alpha)=0$.
   Thus, the operators $\eta,\partial_\eta$ map each basis monomial to zero or a signed basis monomial and have column-sparsity at most $1$.
   Therefore, $Q,Q^*$ have column-sparsity at most $cb(b-1)/2$, and the Laplacian $\Delta=QQ^*+Q^*Q$ has column-sparsity at most
   \begin{equation}
      2\cdot \left(\frac{cb(b-1)}{2}\right)^2 = \frac12 c^2b^2(b-1)^2 = O(c^2 b^4).
   \end{equation}
   Since $\Delta$ is Hermitian, it has the same row-sparsity.
\end{proof}

\begin{lem}\label{lem:laplacian-oracle}
   Given an instance of $\BCH^{\Q(i)}$ of bit length $N$, there exists a $\poly(N)$-time row/column oracle for the basic Laplacian $\Delta_B$.
\end{lem}
\begin{proof}
   Apply the $O(cb^4)$ terms of \eqref{eq:basic-laplacian} to the input monomial, each yielding either zero or a signed monomial times a coefficient in $\Q(i)$.
   Accumulating coefficients of the same monomial and discarding zeros gives the column oracle.
   Hermiticity gives the row oracle.
\end{proof}

\begin{theorem}\label{thm:PSPACE}
   $\BCH^{\Q(i)}$ is $\PSPACE$-complete.
\end{theorem}
\begin{proof}
   For containment, let $D$ be the product of the denominators of the real and imaginary parts of the structure constants $\gamma_{i,j}^p\in \Q(i)$, and define $A=D^2\Delta_B^n$.
   Then $\ker(A) = \ker(\Delta_B^n)$ and $A$ has entries in $\Z[i]$.
   Berkowitz \cite{Berkowitz84} gives a uniform polylogarithmic-depth division-free arithmetic circuit for computing the determinant of a matrix.
   We compute the determinant over $\Z[i]/(2^\ell)$ for $\ell$ sufficiently large so that $2^\ell>|\det A|$ by Hadamard's inequality.
   $\ell$ can be chosen to be at most exponential in the input size, and arithmetic modulo $2^\ell$ has uniform Boolean circuits of depth polylogarithmic in $\ell$. Then we can evaluate the Boolean circuit depth-first in polynomial space using Lemma~\ref{lem:laplacian-oracle} to decide whether $\det(A)=0$.

   For hardness, let $L \in \PSPACE$.
   Fefferman and Lin show that there exists a $\PreciseQMA_1$ verifier for $L$ with just Hadamard and Toffoli gates \cite{feffermanCompleteCharacterizationUnitary2018}.
   Then we can apply the circuit-to-Hamiltonian construction of Eldar and Regev~\cite{eldarQuantumSATQutritCinquit2008} to reduce an input $x$ to a $2$-QSAT instance $H_x$ on qudits, so that $\ker(H_x)\ne 0$ iff $x \in L$.
   To ensure that $H_x$ has entries in $\Q(i)$, we need to make two changes to the circuit.
   (i) We use $H'=e^{i\pi/4}H= \frac{1+i}{2}\begin{psmallmatrix}
   1 & 1\\1 &- 1 
   \end{psmallmatrix}$ instead of the standard Hadamard gate.
   (ii) We decompose the Toffoli gate into CNOT and controlled-$V^{\pm1}$ gates \cite[Lemma~6.1]{Barenco95}, where $V=((1+i)I+(1-i)X)/2$ satisfies $V^2=X$.
   Eldar and Regev note that their triangle Hamiltonian generalizes to arbitrary controlled unitaries \cite{eldarQuantumSATQutritCinquit2008}.
   For $U=V^{\pm1}$, replace $X$ by $U$ on the forward transition and by $U^\dagger$ on the reverse. The soundness lower bound of \cite[Lemma 2]{eldarQuantumSATQutritCinquit2008} holds unchanged.
   Apply the construction of Theorem~\ref{thm:two-qsat-basic-cohomology}, tensoring any one-site projector with the identity on another site and
   using the columns $Pe_j$ of each local projector $P$ as clause vectors in \eqref{eq:qsat-bracket}. These columns have entries in $\Q(i)$ and recover $P$ exactly, since $\sum_j(Pe_j)(Pe_j)^\dagger=P$.
   With $n$ the number of sites, the resulting bracket table is computable in polynomial time and satisfies $\ker(\Delta_B^n)\ne 0$ if and only if $\ker(H_x)\ne 0$.
\end{proof}

\begin{rem}
Let $\mathfrak g$ be as in Definition~\ref{def:bch} with $\K=\Q(\sqrt{-1})$. Consider the real algebra $\mathfrak h$ generated by $y_i',y_i''$, with ambient central coordinates $z_k',z_k''$ and bracket table
\begin{align*}
-[y_i'',y_j'']=[y_i',y_j'] &=\sum_{k=1}^c a_{i,j}^k z_k' + b_{i,j}^k z_k''\\
[y_i',y_j'']=[y_i'',y_j'] &=\sum_{k=1}^c a_{i,j}^k z_k'' - b_{i,j}^k z_k'
\end{align*}
where the rational numbers $a_{i,j}^k$ and $b_{i,j}^k$ are, respectively, the real and imaginary part of $\gamma_{i,j}^k$. Let $\mathfrak g^\pm$ be the subalgebras of the complexification of $\mathfrak h$ generated by $y_i^\pm = \frac{1}{2}(y_i'\pm \sqrt{-1} y_i'')$. It is easy to check that $\mathfrak h\otimes \mathbb C$ decomposes as the direct sum of $\mathfrak g^+$ and $\mathfrak g^-$ so that $H^\bullet_B(\mathfrak h)\otimes \mathbb C\cong H^\bullet_B(\mathfrak g^+)\otimes H^\bullet_B(\mathfrak g^-)$. In particular, taking into account that $\mathfrak g^-$ is isomorphic to $\mathfrak g$ and $\mathfrak g^+$ is obtained from $\mathfrak g^-$ by taking complex conjugate structure constants, we obtain $\alpha(\mathfrak h)=\alpha(\mathfrak g^+)+\alpha(\mathfrak g^-)=2\alpha(\mathfrak g)$. Hence we showed that $\BCH$ over $\mathbb Q$ is $\PSPACE$-hard and thus complete. In light of Remark \ref{rem:nilmanifolds} we obtain that the problem of deciding if the basic cohomology of a compact 2-step nilmanifold is non-vanishing in a given degree is $\PSPACE$-complete.
\end{rem}

\begin{mydef}[Gapped basic cohomology problem]\label{def:gappedBCH}
   The promise problem $\GapBCH^{\K}$ has the same input as Definition~\ref{def:bch}, with $|\gamma_{i,j}^k|\le 1$. Let $N$ denote the input bit length.
   \begin{itemize}
      \item \textbf{Yes:} $\ker(\Delta_B^n)\ne 0$.
      \item \textbf{No:} $\lambda_{\min}(\Delta_B^n)>1/\poly(N)$.
   \end{itemize}
\end{mydef}

\begin{theorem}\label{thm:GapBCH}
   $\GapBCH^{\Q(i)}$ is $\QMA$-complete.
\end{theorem}
\begin{proof}
   Containment follows by sparse Hamiltonian simulation using Lemma~\ref{lem:laplacian-oracle}.
   For hardness, apply the reduction of Theorem~\ref{thm:PSPACE} to the perfectly complete verifier of~\cites{GR,LV26}. On NO instances, \(H_x\) has inverse-polynomial ground energy by \cite{eldarQuantumSATQutritCinquit2008}, hence so does \(\Delta_B^n\) by the proof of
   Theorem~\ref{thm:gapped-hardness}.
\end{proof}

\section{$L_\infty$-algebras and the General Quantum Satisfiability Problem}\label{sec:linfty}

In this section we extend the results of Section \ref{sec:4} to arbitrary instances of $k$-QSAT for $k\geq 2$. Just as 2-local constraints were encoded by Lie brackets, to encode $k$-local clauses we need to employ $k$-ary operations. The right framework to do so is that of 2-step nilpotent $L_\infty$-algebras. We recall these algebras, their associated hypergraph construction and their basic cohomology, and prove Theorem~\ref{thm:Linfty-qsat}, which identifies the satisfying space of an arbitrary QSAT instance with the degree-$n$ basic cohomology of a 2-step nilpotent $L_\infty$-algebra. This shows that the dictionary developed in this paper is not tied to locality 2.

\begin{mydef}
Let $d_1,\ldots,d_n$ be integers greater than one. A hypergraph $G$ on $\sum_{i=1}^n d_i$ vertices  has a $(d_1,\ldots,d_n)$ {\it clique partition} if $G$ admits the graph $K_{d_1}+K_{d_2}+\cdots+K_{d_n}$ as a spanning subhypergraph. 
\end{mydef}

\begin{prop}
Let $I$ be an instance of CSP on $n$ variables with domain sizes $d_1,\ldots,d_n\ge 2$. Then there exists a hypergraph $G_I$ with a $(d_1,\ldots,d_n)$ clique partition such that $I$ is satisfiable if and only if $\alpha(G_I)=n$. Conversely, given a hypergraph $G$ with a $(d_1,\ldots,d_n)$ clique partition there exists an instance $I_G$ of CSP with the same domain sizes $d_1,\ldots, d_n$ such that $\alpha(G)=n$ if and only if $I_G$ is satisfiable.
\end{prop}

\begin{proof}
The proof is similar to that of Proposition \ref{prop:binary-csp-independent-sets} with one hyperedge added to $K_{d_1}+K_{d_2}+\cdots+K_{d_n}$ for each forbidden assignment.
\end{proof}

\begin{mydef}
Let $\mathfrak g=\bigoplus_i \mathfrak g^i$ be a $\mathbb Z$-graded complex vector space that is finite dimensional in each degree and bounded below. Let $\mathfrak g[1]^\vee$ be the shifted dual vector space, so that $(\mathfrak g[1]^\vee)^i$ is the dual to $\mathfrak g^{1-i}$. For each $k>0$, let $l_k$ be a multilinear graded antisymmetric operation of degree $2-k$ on $\mathfrak g$ i.e.\ a linear map $l_k:\BigWedge^k \mathfrak g\to \mathfrak g$ such that if $x_r\in \mathfrak g^{i_r}$ for each $r\in \{1,\ldots,k\}$ then $l_k(x_1,x_2,\ldots,x_k)$ is in $\mathfrak g^{i_1+\cdots+i_k+2-k}$. We say that the maps $\{l_k\}$ form a {\it 2-step nilpotent $L_\infty$-algebra} on $\mathfrak g$ if 
\begin{equation}
 l_k(l_j(x_1,\ldots, x_j),x_{j+1},\ldots,x_{j+k-1})=0
\end{equation}
for all $k,j\ge 1$ and for all $x_1,\ldots,x_{j+k-1}\in \mathfrak g$.
\end{mydef}

\begin{mydef} Let $\mathfrak g$ be an $L_\infty$-algebra with operations $l_k$. Let $\mathfrak g[1]^\vee$ be the shifted dual of $\mathfrak g$ so that $(\mathfrak g[1]^\vee)^i$ is the dual vector space of $\mathfrak g^{1-i}$. For each $k\ge 1$, let $Q_k:\mathfrak g[1]^\vee\to {\rm Sym}(\mathfrak g[1]^\vee)$ be the (degree 1) transpose map of $l_k$. Assume that for every $\xi\in\mathfrak g[1]^\vee$, $Q_k(\xi)=0$ for all but finitely many $k$ so that  the unique extension $Q$ of $\sum_{k=1}^\infty Q_k$ to ${\rm Sym}(\mathfrak g[1]^\vee)$ by graded derivations is well defined. Since $Q^2=0$, it defines a cochain complex on ${\rm Sym}(\mathfrak g[1]^\vee)$, whose cohomology we denote by $H^\bullet(\mathfrak g)$.
\end{mydef}

\begin{example}
Every \tNLA\ $\mathfrak g$ is a 2-step nilpotent $L_\infty$-algebra concentrated in degree $0$ (i.e. $\mathfrak g^0=\mathfrak g$), $l_2(x,y)=[x,y]$ for all $x,y\in \mathfrak g$ and $l_k=0$ for all $k\neq 2$. Moreover, in this case $({\rm Sym}(\mathfrak g[1]^\vee),Q)$ coincides with the Chevalley-Eilenberg complex of $\mathfrak g$ and $H^\bullet(\mathfrak g)$ with its cohomology. 
\end{example}

\begin{rem}
The 2-step nilpotent $L_\infty$-algebras $\mathfrak g$ used in this paper are {\it generated in degree 0} in the sense that $\mathfrak g$ is concentrated in degree at most 1 and one can find bases $\{y_1,\ldots,y_b,z^2_1,\ldots, z^2_{c_2}\}$ of $\mathfrak g^0$ and $\{z_1^k,\ldots,z_{c_k}^k\}$ of $\mathfrak g^{2-k}$ for each positive $k\neq 2$ so that the non-zero $L_\infty$ operations can be written as $l_k(y_{i_1},\ldots,y_{i_k})=\sum_{p=1}^{c_k} \gamma_{i_1\cdots i_k}^p z_p^k$ for all $i_1<i_2<\cdots<i_k$ and suitable structure constants $\gamma_{i_1\cdots i_k}^p\in \mathbb C$. Let $\mathfrak g[1]^\vee$ be spanned by functions $\theta_i$ (dual to $y_i)$ and $\varphi_j^k$ (dual to $z_j^k)$. Then  ${\rm Sym}(\mathfrak g[1]^\vee)$ can be thought of as the space of complex polynomials in the variables $\theta_i$ and $\varphi_j^k$. Because of the grading, the $\theta_i$ and $\varphi_j^k$ with $k$ even are odd variables while the $\varphi_j^k$ with $k$ odd are even variables. In particular, (unlike the Lie algebra case) ${\rm Sym}(\mathfrak g[1]^\vee)$ is not necessarily finite-dimensional. Physically, ${\rm Sym}(\mathfrak g[1]^\vee)$ can be thought of as the Hilbert space generated by fermions $\theta_i$ and $\varphi_j^k$ for $k$ even and by bosons $\varphi_j^k$ for $k$ odd. Then
\begin{equation}
Q=\sum_{k=1}^\infty \sum_{p=1}^{c_k} \sum_{1\le i_1<\cdots<i_k\le b} \gamma_{i_1,\ldots,i_k}^p \theta_{i_1}\cdots\theta_{i_k} \frac{\partial}{\partial \varphi_p^k}
\end{equation}
can be thought of as a supercharge with adjoint 
\begin{equation}
Q^*=\sum_{k=1}^\infty \sum_{p=1}^{c_k} \sum_{1\le i_1<\cdots<i_k\le b} \overline \gamma_{i_1,\ldots,i_k}^p \varphi_p^k \frac{\partial}{\partial \theta_{i_k}}\cdots \frac{\partial}{\partial \theta_{i_1}}\,.
\end{equation}
Just as in the Lie algebra case, $Q$ and $Q^*$ give rise to a structure of supersymmetric quantum mechanics on ${\rm Sym}(\mathfrak g[1]^\vee)$ with Hamiltonian $H=\frac{1}{2}(QQ^*+Q^*Q)$. The space of zero-energy states of $H$ is isomorphic to the cohomology $H^\bullet(\mathfrak g)$ of the 2-step nilpotent $L_\infty$-algebra $\mathfrak g$. Furthermore, the space of zero-energy states of $H$ of fermion number $i$ represented by polynomials in the $\theta_i$ variables only is the {\it $i$-th basic cohomology} $H^i_B(\mathfrak g)$ of $\mathfrak g$. It coincides with the kernel of the restriction $\Delta_B$ of $\Delta=QQ^*+Q^*Q$ to the sector of polynomials in the $\theta_i$ variables only. Since this sector is finite dimensional, $\Delta_B$ can be represented by a finite-sized matrix even though ${\rm Sym}(\mathfrak g[1]^\vee)$ may be infinite-dimensional. 
\end{rem}

\begin{mydef}
The {\it independence number} of a 2-step nilpotent $L_\infty$-algebra $\mathfrak g$ is the largest integer $\alpha(\mathfrak g)$ such that $H^{\alpha(\mathfrak g)}_B(\mathfrak g)\neq 0$.
\end{mydef}

\begin{mydef}
Let $d_1,\ldots,d_n$ be integers greater than one. A 2-step nilpotent $L_\infty$-algebra $\mathfrak g$ has a {\it $(d_1,\ldots,d_n)$ clique partition} if it is generated in degree 0 and $\mathfrak g^0$ has a $(d_1,\ldots,d_n)$ clique partition.
\end{mydef}

\begin{theorem}\label{thm:Linfty-qsat}
Let $I$ be an instance of QSAT on $n$ qu-$d$-its of dimensions $d_1,\ldots,d_n$. Then there exists a 2-step nilpotent $L_\infty$-algebra $\mathfrak g_I$ with a $(d_1,\ldots,d_n)$ clique partition such that the space of zero-energy states for the Hamiltonian defined by $I$ is canonically isomorphic with $H^n_B(\mathfrak g_I)$. In particular, $I$ is satisfiable if and only if $\alpha(\mathfrak g_I)=n$. 
\end{theorem}

\begin{proof}
With the machinery of $L_\infty$-algebras in place, the proof is entirely analogous to that of Theorem \ref{thm:two-qsat-basic-cohomology} so we will be brief. Suppose that the Hamiltonian $H$ of the instance $I$ contains a term $H_p$ of the form $\ket{\psi^p}\bra{\psi^p}\otimes {\rm I}_p$ where $\ket{\psi^p}\bra{\psi^p}$ is now a $k$-local rank 1 projector acting on qu-$d$-its $p^{(1)}<p^{(2)}<\cdots<p^{(k)}$ and ${{\rm I}}_p$ acting as the identity on the remaining $n-k$ qu-$d$-its. Let $\psi^p_{i_1,\ldots,i_k}$ be the coefficients of the expansion of $\ket{\psi^p}$ with respect to fixed basis of the qu-$d$-its on which it acts. Then the $L_\infty$-algebra structure is encoded by the supercharge $Q=Q_1+Q_2$ with
\[
Q_1=\sum_{l=1}^n \sum_{0\le i<j\le d_l-1} \theta_i^l \theta_j^l \frac{\partial}{\partial \varphi_{i,j}^l}
\]
and
\[
Q_2=
\sum_p\sum_{i_1,\ldots,i_k}\psi^p_{i_1\cdots i_k}\,
\theta_{i_1}^{p^{(1)}}\cdots\theta_{i_{k_p}}^{p^{(k_p)}}\frac{\partial}{\partial \varphi_p}
\]
The vector space underlying $\mathfrak g_I$ is generated by the degree $0$ generators $y_i^l$ with the span of all the $l_k(y_{i_1}^{l_1},\ldots,y_{i_k}^{l_k})$. Just as before, this gives rise to a corresponding decomposition of the basic Laplacian $\Delta_B=\Delta_{B,1}+\Delta_{B,2}$ with the degree $n$ sector of the kernel of $\Delta_{B,1}$ being canonically identified with the Hilbert space of the quantum system defined by $I$. Each clause $p$ of $I$ defines a subspace $\mathcal K_p$ equal to the span of $Q(\varphi_p)$ tensored with the Hilbert spaces of the qudits on which $H_p$ does not act. Hence $\mathcal K_p$ is, by definition, orthogonal to the satisfying subspace and to the kernel of the $p$ term in $\Delta_{B,2}$. Owing to a straightforward generalization of Remark \ref{rem:basic-cohomology-quotient} to $L_\infty$-algebras \cite{AldiBevins24}, $H^n_B(\mathfrak g_I)$ is identified with the orthogonal complement of $\sum_p \mathcal K_p$ and thus with the intersection of the kernels of the $H_p$.
\end{proof}

\subsection*{Acknowledgements}

The results in this paper were obtained while MA was visiting Paderborn University. MA is grateful for the hospitality and the excellent working conditions. SG and DR acknowledge support from the Deutsche Forschungsgemeinschaft (DFG), project 563388236 (Bridge-QS, SPP 2514). SG additionally acknowledges support
from DFG project 572703436 (QPUP), EU QuantERA/DFG project 583918116 (SDPCODE), and
BMFTR (PhoQuant).

\subsection*{AI Statement}

AI tools were used to obtain feedback regarding the exposition of preliminary drafts of this manuscript. The definitions, theorems, and proofs are due to the authors who take full responsibility for the results presented here.

\printbibliography

\end{document}